\documentclass[journal]{IEEEtran}

\usepackage[T1]{fontenc}
\usepackage{amsmath,amssymb}
\usepackage{graphicx}
\usepackage{booktabs}
\usepackage{tikz}
\usetikzlibrary{arrows.meta,positioning,calc,decorations.pathmorphing,shapes.misc}
\usepackage{standalone}
\usepackage{cite}
\usepackage{url}

\newif\ifshowsize \showsizetrue   
\immediate\write18{texcount -1 -sum=1,1,0 -utf8 -q storage_magazine.tex > \jobname.wcount}
\newcommand{\bodywords}{\IfFileExists{\jobname.wcount}{\input{\jobname.wcount}\unskip}{??}}
\makeatletter
\newcounter{nrefs}
\AtBeginDocument{\let\orig@bibitem\bibitem
  \def\bibitem{\stepcounter{nrefs}\orig@bibitem}}
\AtEndDocument{%
  \immediate\write\@auxout{\gdef\string\numfigs{\the\numexpr\value{figure}+\value{table}\relax}}%
  \immediate\write\@auxout{\gdef\string\numrefs{\thenrefs}}}
\makeatother
\providecommand{\numfigs}{??}\providecommand{\numrefs}{??}

\begin{document}
\title{Keep, Transform or Cut Off: Storage as a Network Resource in Satellite
Systems}

\author{Beatriz~Soret\vspace{-1em}
\noindent \thanks{\noindent B. Soret is with the Telecommunications Research Institute, University of M\'alaga, M\'alaga, Spain. Her work is in part supported by the Spanish Ministerio de Ciencia, Innovación y Universidades under grant PID2025-169326OB-I00}
\vspace{-1em}}

\maketitle

\begin{abstract}
Satellite networks are intermittent and resource-constrained by construction, so information must wait for contacts, computing and energy. Storage is what makes waiting possible, yet it is rarely treated as a network resource: routing tends to simplify it, delay-tolerant networking manages it node by node, and mission design sizes it for bits. This is no longer enough as satellites become edge computers and data centers in orbit. There, information in transit, on its way to a destination, and information at rest, such as archives and AI models kept on board for later use, share the same memory, processor and battery, and much of it loses value over time. This article advocates treating storage as a network resource for information both in transit and at rest. To quantify its role, we define the space-time capacity as the largest value a network can deliver by moving information in space and in time. To approach it, each stored item can wait, be transformed into, e.g., a semantic representation or inference, be moved to another node, or be cut off, and no single action is best for all items. Simple examples show that storage should be sized by how fast information loses value, and that inter-satellite links can trade for storage by turning the memories of different satellites into one shared memory.
\end{abstract}
\vspace{-1em}

\section{Introduction}

\begin{figure}[!t]
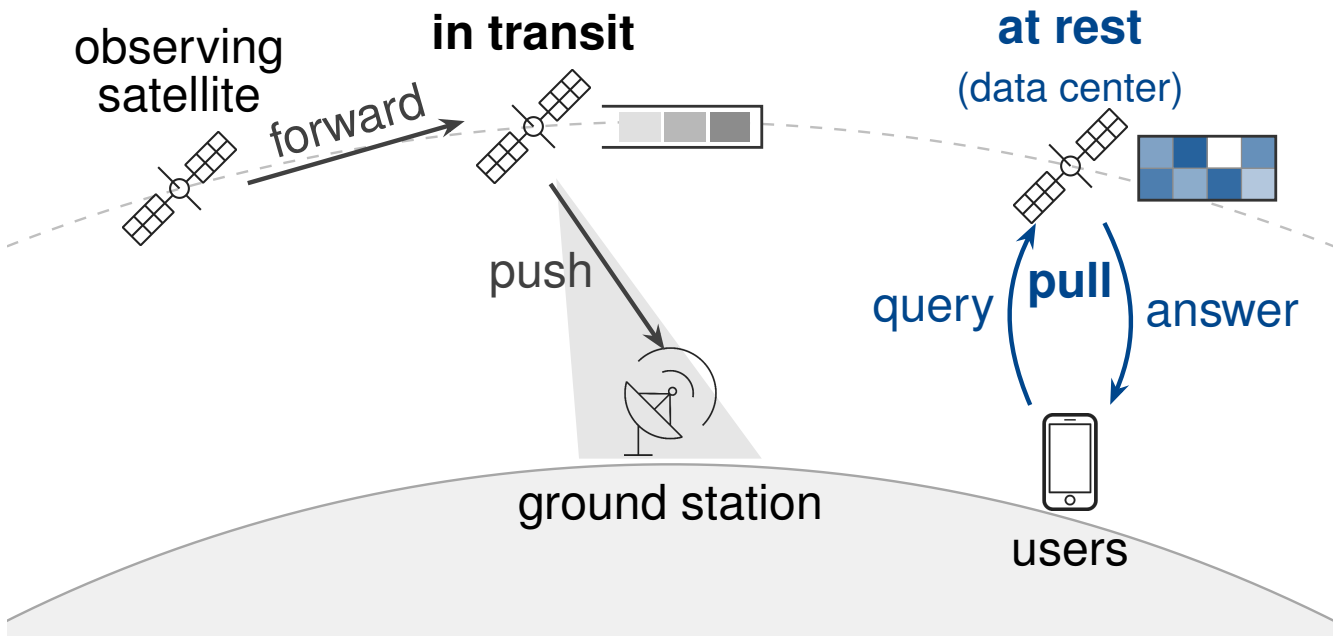

\centering
\includestandalone[width=\columnwidth]{Figs/Fig_network}
\caption{Two roles of storage: (\textit{i}) Information in transit waits for the next contact and is pushed towards its destination, as with onboard edge intelligence. (\textit{ii}) Information at rest is kept in orbit while useful and pulled by queries, as in data centers in orbit.}
\label{fig:network}\vspace{-1em}
\end{figure}

Satellites are no longer only sources and relays. With orbital edge computing~\cite{denby2020oec,soret2026edge}, Earth-observation satellites run inference on board and downlink what they found instead of the raw data. With distributed data stores in orbit~\cite{ott2025datastore} and orbital data centers~\cite{AGUERAYARCAS2026102678}, satellites are also starting to keep content, archives and AI models, to be queried from the ground or by other satellites. These two trends correspond to the two roles that storage plays in a satellite network (Fig.~\ref{fig:network}). Borrowing the terms used
in computing security, information is (\textit{i})~\emph{in transit} when it is held until it can be pushed towards its destination; and (\textit{ii})~\emph{at rest} when it is kept in orbit to be used later, by queries from the ground or other satellites, or by the satellite's own processing, as with archives or AI models. While it is being processed, it is
\emph{in use}.

Both trends put storage, long taken for granted in satellite networks, at the center of their design. Downlink capacity grows more slowly than the data generated, so satellites already keep far more than they can deliver. Much of
what is captured waits in memory for hours or days, and most of it is never downlinked~\cite{du2024earthplus}. Information also waits for computing and energy, which are not always available where and when it is produced. 
Existing models capture this coupling only partially. Delay-tolerant networking holds bundles until the next contact~\cite{rfc9171}, and its buffer management decides, node by node, which bundles to forward or drop first, in some cases to maximize a utility such as delivery before a deadline~\cite{balasubramanian2007rapid}. Mission planning schedules
observations and downlinks by priority or profit, with the memory as a constraint~\cite{wang2021aeos}. Capacity analyses on time-expanded graphs represent storage as edges~\cite{li2017stag}, but count bits, so time in storage is free. Orbital edge computing~\cite{denby2020oec} and data stores in orbit~\cite{ott2025datastore} decide what to compute and what to keep, taking the memory beneath them as given. Semantic and goal-oriented communication preserves most of the value of an observation with a fraction of its bits~\cite{gunduz2023beyond} but, like age of information~\cite{kaul2012}, it evaluates information at the receiver. Each of these models covers part of the problem, but none measures, across the network, the value lost while waiting, or how storage should be allocated to preserve it. In practice, storage is still handled with fixed rules: memories sized for the volume of data, deletion priorities fixed per file, and data sent oldest first, a practice that operators have only recently begun to revise~\cite{esa_s3_fires}.

All of this matters because storage, computing and communication draw on the same two budgets, time and energy. Time is bounded by contacts, by processing and by how fast information loses value; energy, by a battery recharged only in sunlight.
Storage bridges these constraints by holding information until a contact, the processor or cheaper energy is available. At the same time, the memory draws power, and computing itself needs storage for its inputs, models and results. Deciding what to keep, what to compute and what to send is therefore a single problem.

This article takes a first step towards integrating storage into the joint resource optimization of a satellite network with time and energy budgets, with the value delivered to the destination as the figure of merit. The goal is a common framework to decide what information to store, where, for how long and in which form, whether it is in transit or at rest. For this, we define four actions for each stored item, namely waiting, transforming, moving and cutting off. 
Links move information in space and storage moves it in time. The \emph{space-time capacity} is the largest value per unit time that a network can deliver when it plans storage, links and processing jointly. This capacity extends the maximum flow from bits to value, and holds for any value function, including the general case in which the value of a set of items is not the sum of their values because, e.g., observations overlap or a model is of little use without the data it processes. Examples with independent items, the simplest case, illustrate the main trade-offs.

\section{Storage in Satellite Networks}

In communications and networking literature, storage is commonly modeled as a buffer of a given size, often infinite, which can be analyzed with queueing theory. It treats waiting as a delay to be bounded. The buffer is assumed to be infinitely fast, free in energy and unchanged over the mission. This abstraction is adequate when storage absorbs short-term mismatches between arrivals and departures. Onboard mass memories, however, hold information for minutes to days, both in transit and at rest, and are coupled to computing and communication through the same time and energy budgets. This is where a richer model is convenient.

\subsection{Satellite networks}

A satellite network is a set of nodes in orbit and on the ground connected by intermittent links given by the topology. Networks are moving from single constellations, each designed for one service, towards heterogeneous systems that integrate satellites in low, medium and geostationary orbits, relay satellites, data centers in orbit and on the ground, ground stations and terrestrial networks. In this heterogeneous landscape, nodes differ by orders of magnitude in storage, computing and energy, from small satellites with a few gigabytes and watts to relays and data centers in orbit. Together they form a storage hierarchy, like that of a computer, in which information can be kept at different levels and moved between them, and the same satellite can be a source, a relay, a data store and a computing node at different times.

The evolution of satellite networks is largely predictable. Orbits determine the positions of the nodes, and therefore the contact windows, the geometry and nominal capacity of each link, and the periods of sunlight and eclipse. Other events are random, such as weather conditions, link outages, the scheduling of ground stations shared by several missions, the arrival of queries, and the outcome of onboard processing. Knowledge is uneven across the network, though. A satellite knows its own memory and battery, but it learns the state of others only through the same intermittent links that carry the data. Resource decisions, including storage, can rely on full knowledge of the predictable part, but only on partial knowledge of the rest.

\subsection{Inside a satellite}

\begin{figure*}[t]
\centering

\definecolor{acc}{RGB}{0,70,140}
\definecolor{cut}{RGB}{180,30,30}
\definecolor{sun}{RGB}{235,175,40}
\definecolor{lg}{gray}{0.95}

\providecommand{\queue}[6]{%
  \pgfmathsetmacro{\sw}{#3/#5}
  \foreach \k in {1,...,#5} {
    \pgfmathsetmacro{\xa}{#1+#3-\k*\sw}
    \pgfmathparse{\k<=#6 ? 1 : 0}
    \ifnum\pgfmathresult=1
      \fill[acc!22] (\xa,#2) rectangle ++(\sw,#4);
    \fi
    \draw[black!55, line width=0.4pt] (\xa,#2) -- ++(0,#4);
  }
  \draw[black!80, line width=0.8pt] (#1,#2) -- ++(#3,0) -- ++(0,#4) -- ++(-#3,0);
}

\begin{tikzpicture}[
  font=\sffamily\small,
  >={Stealth[length=2mm]},
  lbl/.style={font=\sffamily\footnotesize, align=center},
  sym/.style={font=\footnotesize},
  srv/.style={circle, draw=black!80, line width=0.8pt, fill=white, minimum size=7.5mm, inner sep=0pt, font=\footnotesize},
  flow/.style={->, line width=0.9pt, black!75},
  pwr/.style={->, line width=0.6pt, sun!85!black, densely dashed},
  badge/.style={text=white, font=\sffamily\bfseries\small, inner sep=3pt, minimum width=1.6cm},
  ctl/.style={->, line width=0.6pt, black!60, dash pattern=on 1.5pt off 1.5pt},
]

  \fill[black!6] (1.1,0.0) rectangle (11.25,2.35);
  \fill[acc!8] (3.6,2.95) rectangle (9.75,4.75);
\node[font=\sffamily\footnotesize, black!65, anchor=south west] at (1.15,0.05) {communication pipeline};
\node[font=\sffamily\footnotesize, acc, anchor=north east] at (9.7,4.72) {computing pipeline};
\draw[black!60, line width=0.7pt, dashed] (1.0,-2.75) rectangle (11.45,5.2);
\node[font=\sffamily\bfseries, anchor=north west] at (1.15,5.15) {In transit};

\fill[acc!80] (2.850,1.130) rectangle (3.250,1.520);
\draw[acc!60!black, line width=0.3pt] (2.850,1.130) rectangle (3.250,1.520);
\fill[acc!90] (2.690,1.130) rectangle (2.810,1.520);
\draw[acc!60!black, line width=0.3pt] (2.690,1.130) rectangle (2.810,1.520);
\fill[acc!85] (2.350,1.130) rectangle (2.650,1.520);
\draw[acc!60!black, line width=0.3pt] (2.350,1.130) rectangle (2.650,1.520);
\draw[black!80, line width=0.8pt] (1.800,1.050) -- ++(1.500,0) -- ++(0,0.550) -- ++(-1.500,0);
\node[lbl, below] at (2.55,1.0) {ingress};
\draw[flow] (-0.2,2.05) .. controls (0.9,2.05) and (1.0,1.325) .. (1.75,1.325);
\draw[flow] (-0.2,1.325) -- (1.75,1.325);
\draw[flow] (-0.2,0.6) .. controls (0.9,0.6) and (1.0,1.325) .. (1.75,1.325);
\node[lbl, anchor=east] at (-0.25,2.05) {own sensors};
\node[lbl, anchor=east] at (-0.25,1.325) {other satellites};
\node[lbl, anchor=east] at (-0.25,0.6) {ground uplink};

\fill[acc!30] (6.900,0.930) rectangle (7.450,1.720);
\draw[acc!60!black, line width=0.3pt] (6.900,0.930) rectangle (7.450,1.720);
\fill[acc!55] (6.740,0.930) rectangle (6.860,1.720);
\draw[acc!60!black, line width=0.3pt] (6.740,0.930) rectangle (6.860,1.720);
\fill[acc!40] (6.250,0.930) rectangle (6.700,1.720);
\draw[acc!60!black, line width=0.3pt] (6.250,0.930) rectangle (6.700,1.720);
\fill[acc!65] (5.990,0.930) rectangle (6.210,1.720);
\draw[acc!60!black, line width=0.3pt] (5.990,0.930) rectangle (6.210,1.720);
\fill[acc!85] (5.850,0.930) rectangle (5.950,1.720);
\draw[acc!60!black, line width=0.3pt] (5.850,0.930) rectangle (5.950,1.720);
\fill[acc!75] (5.310,0.930) rectangle (5.810,1.720);
\draw[acc!60!black, line width=0.3pt] (5.310,0.930) rectangle (5.810,1.720);
\fill[acc!8] (4.770,0.930) rectangle (5.270,1.720);
\draw[acc!60!black, line width=0.3pt] (4.770,0.930) rectangle (5.270,1.720);
\draw[black!80, line width=0.8pt] (4.100,0.850) -- ++(3.400,0) -- ++(0,0.950) -- ++(-3.400,0);
\node[srv] (rw) at (8.55,1.325) {};
\draw[flow] (3.3,1.325) -- (4.05,1.325);
\draw[flow] (7.5,1.325) -- (rw.west);

\node[lbl, anchor=south] at (5.8,1.82) {mass memory};

\foreach \a/\b/\v in {5.50/5.95/45, 5.15/5.46/70, 4.50/5.11/35, 4.22/4.46/80} {
  \fill[acc!\v] (\a,3.33) rectangle (\b,3.72);
  \draw[acc!60!black, line width=0.3pt] (\a,3.33) rectangle (\b,3.72);}
\draw[black!80, line width=0.8pt] (4.100,3.250) -- ++(1.900,0) -- ++(0,0.550) -- ++(-1.900,0);

\node[srv] (cpu) at (7.15,3.525) {};
\draw[flow] (6.0,3.525) -- (cpu.west);
\node[lbl, anchor=west, align=left] at (7.6,3.525) {compression,\\[-2pt]inference,\\[-2pt]learning};
\node[lbl, anchor=south] at (5.05,3.82) {working memory};
\draw[->, acc, line width=1.4pt] (4.45,1.85) -- (4.45,3.2);
\draw[->, acc, line width=1.4pt] (cpu.south) -- (7.15,1.85);
\node[badge, fill=acc] at (5.8,2.6) {Transform};
\node[lbl, acc, anchor=west] at (7.3,2.65) {smaller, most of the value};

\draw[->, acc, line width=1.4pt] (7.3,0.85) .. controls (7.3,-0.35) and (6.2,-0.35) .. (6.2,0.8);
\node[badge, fill=acc] at (6.75,-0.55) {Wait};
\node[lbl, acc] at (6.75,-0.98) {loses freshness};

\draw[->, cut, line width=1.4pt] (5.0,0.93) -- (4.55,0.05);
\node[cross out, draw=cut, line width=1.2pt, minimum size=3mm] at (4.45,-0.12) {};
\node[badge, fill=cut, anchor=north] at (4.3,-0.38) {Cut off};
\node[lbl, cut, anchor=north] at (4.3,-0.85) {no longer\\[-2pt]worth keeping};

\fill[acc!90] (10.900,1.805) rectangle (11.000,2.145);
\draw[acc!60!black, line width=0.3pt] (10.900,1.805) rectangle (11.000,2.145);
\fill[acc!85] (10.760,1.805) rectangle (10.860,2.145);
\draw[acc!60!black, line width=0.3pt] (10.760,1.805) rectangle (10.860,2.145);
\fill[acc!60] (10.370,1.805) rectangle (10.720,2.145);
\draw[acc!60!black, line width=0.3pt] (10.370,1.805) rectangle (10.720,2.145);
\draw[black!80, line width=0.8pt] (9.750,1.725) -- ++(1.300,0) -- ++(0,0.500) -- ++(-1.300,0);
\fill[acc!90] (10.880,0.505) rectangle (11.000,0.845);
\draw[acc!60!black, line width=0.3pt] (10.880,0.505) rectangle (11.000,0.845);
\fill[acc!80] (10.720,0.505) rectangle (10.840,0.845);
\draw[acc!60!black, line width=0.3pt] (10.720,0.505) rectangle (10.840,0.845);
\draw[black!80, line width=0.8pt] (9.750,0.425) -- ++(1.300,0) -- ++(0,0.500) -- ++(-1.300,0);
\draw[flow] (rw.north east) -- (9.7,1.975);
\draw[flow] (rw.south east) -- (9.7,0.675);
\node[lbl, below] at (10.4,0.42) {egress};
\draw[->, line width=1.4pt, acc] (11.05,1.975) -- (13.15,1.975);
\draw[->, line width=1.4pt, acc] (11.05,0.675) -- (13.15,0.675);

\node[badge, fill=acc] at (12.3,1.325) {Move};
\node[draw=black!70, fill=lg, minimum width=2.0cm, minimum height=0.8cm, align=center, font=\sffamily\footnotesize]
  (nb) at (14.2,1.975) {neighbor\\[-2pt]satellite};
\node[draw=black!70, fill=lg, minimum width=2.0cm, minimum height=0.8cm, align=center, font=\sffamily\footnotesize]
  (gs) at (14.2,0.675) {ground\\[-2pt]station};
\node[lbl, black!70] at (14.2,2.85) {occupies storage\\[-2pt]elsewhere};

\draw[black!80, line width=0.8pt] (1.95,-2.15) rectangle (2.75,-1.75);
\fill[black!80] (2.75,-2.02) rectangle (2.83,-1.88);
\fill[sun] (2.0,-2.1) rectangle (2.45,-1.8);

\foreach \a/\c in {-0.9/sun, -0.6/sun, -0.3/black!75, 0.0/sun, 0.3/sun, 0.6/black!75} {\fill[\c] (\a,-2.05) rectangle ++(0.3,0.2);}
\draw[->, line width=1pt, sun!80!black] (0.95,-1.95) -- (1.9,-1.95);
\node[lbl, anchor=south east] at (0.9,-1.8) {sunlight / eclipse};
\node[lbl, anchor=west, align=left] at (3.0,-1.95) {shared battery};
\end{tikzpicture}\\[4pt]
\definecolor{acc}{RGB}{0,70,140}
\definecolor{cut}{RGB}{180,30,30}
\definecolor{sun}{RGB}{235,175,40}
\definecolor{lg}{gray}{0.95}
\definecolor{rest}{RGB}{0,125,110}

\begin{tikzpicture}[
  font=\sffamily\small,
  >={Stealth[length=2mm]},
  lbl/.style={font=\sffamily\footnotesize, align=center},
  flow/.style={->, line width=0.9pt, black!75},
  badge/.style={text=white, font=\sffamily\bfseries\small, inner sep=3pt, minimum width=1.6cm},
]

\draw[black!60, line width=0.7pt, dashed] (1.0,-2.4) rectangle (11.45,4.3);
\node[font=\sffamily\bfseries, anchor=north west] at (1.15,4.25) {At rest};

\foreach \a/\b/\v in {3.10/3.65/80, 3.70/3.95/20, 4.00/4.80/60, 4.85/5.10/12, 5.15/5.85/90, 5.90/6.40/35} {
  \fill[rest!\v] (\a,0.88) rectangle (\b,1.72);
  \draw[rest!60!black, line width=0.3pt] (\a,0.88) rectangle (\b,1.72);}
\draw[black!80, line width=0.8pt] (3.0,0.8) rectangle (6.5,1.8);
\node[lbl, anchor=south] at (4.75,1.82) {mass memory: archives, models};

\draw[flow] (-0.2,1.3) -- (2.95,1.3);
\node[lbl, anchor=east] at (-0.25,1.3) {data from\\[-2pt]other satellites};
\draw[flow, rest] (-0.2,3.1) -- (6.95,3.1);
\node[lbl, anchor=east, text=rest] at (-0.25,3.1) {queries};

\node[circle, draw=black!80, line width=0.8pt, fill=white, minimum size=9mm] (cpu) at (7.45,3.1) {};
\node[lbl, anchor=south] at (7.45,3.55) {processor};
\draw[->, rest, line width=1.4pt] (6.2,1.85) .. controls (6.2,2.5) and (6.6,2.8) .. (cpu.south west);
\node[lbl, text=rest, anchor=west] at (6.75,2.15) {read};
\draw[->, rest, line width=1.4pt] (cpu.east) -- (13.15,3.1);
\node[lbl, text=rest, anchor=south] at (12.3,3.15) {answers};

\draw[->, acc, line width=1.4pt] (6.1,0.8) .. controls (6.1,-0.35) and (5.0,-0.35) .. (5.0,0.75);
\node[badge, fill=acc] at (5.55,-0.6) {Keep};
\node[lbl, acc] at (5.55,-1.03) {while queried};
\draw[->, cut, line width=1.4pt] (3.85,0.85) -- (3.4,0.0);
\node[cross out, draw=cut, line width=1.2pt, minimum size=3mm] at (3.32,-0.17) {};
\node[badge, fill=cut, anchor=north] at (3.2,-0.42) {Cut off};
\node[lbl, cut, anchor=north] at (3.2,-0.9) {rarely queried};
\draw[->, acc, line width=1.4pt] (6.55,1.3) -- (13.15,1.3);
\node[badge, fill=acc] at (9.2,1.3) {Move};
\node[lbl, acc, anchor=north] at (9.2,1.0) {replicate or migrate};

\node[draw=black!70, fill=lg, minimum width=2.0cm, minimum height=0.8cm, align=center, font=\sffamily\footnotesize]
  at (14.2,3.1) {users};
\node[draw=black!70, fill=lg, minimum width=2.0cm, minimum height=0.8cm, align=center, font=\sffamily\footnotesize]
  at (14.2,1.3) {other data\\[-2pt]center};

\draw[black!80, line width=0.8pt] (1.95,-1.95) rectangle (2.75,-1.55);
\fill[black!80] (2.75,-1.82) rectangle (2.83,-1.68);
\fill[sun] (2.0,-1.9) rectangle (2.45,-1.6);
\foreach \a/\c in {-0.9/sun, -0.6/sun, -0.3/black!75, 0.0/sun, 0.3/sun, 0.6/black!75} {\fill[\c] (\a,-1.85) rectangle ++(0.3,0.2);}
\draw[->, line width=1pt, sun!80!black] (0.95,-1.75) -- (1.9,-1.75);
\node[lbl, anchor=south east] at (0.9,-1.6) {sunlight / eclipse};
\node[lbl, anchor=west, align=left] at (3.0,-1.75) {shared battery};
\path (15.338,0);
\end{tikzpicture}
\caption{Storage inside a satellite, for information in transit (top), as in an observation satellite with onboard intelligence, and at rest (bottom), as in a data center in orbit. In transit, information waits in the mass memory and loses value as it ages; each item can wait, be transformed into a smaller one, be cut off, or be moved to another node. At rest, archives and models are kept while they are queried; items are kept, cut off when rarely queried, or moved by replicating or migrating them, and the processor reads them to answer queries. The shared battery is charged during sunlight.}
\label{fig:node}
\end{figure*}
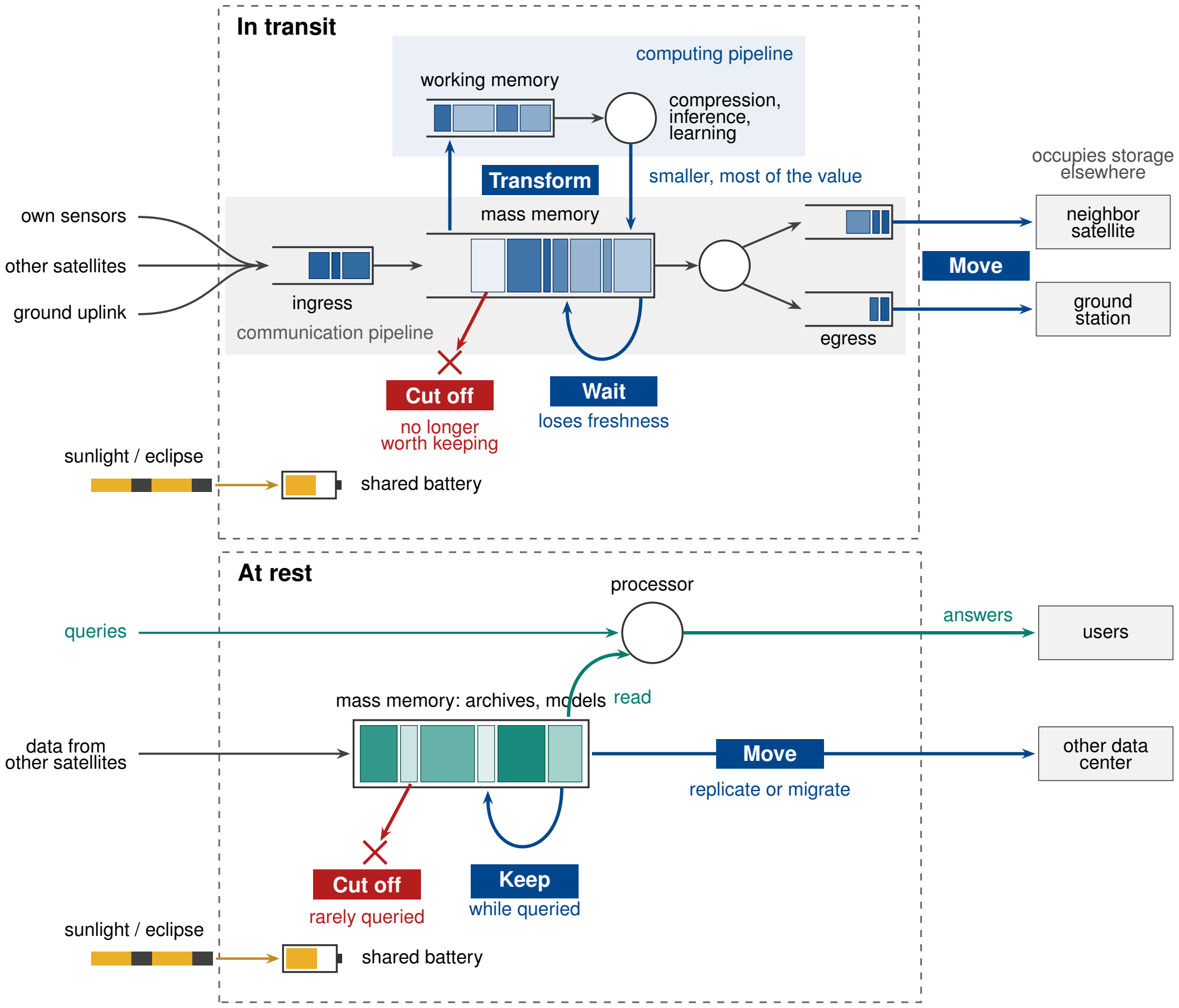

Inside each satellite, there is a small network of queues. Fig.~\ref{fig:node} illustrates the two representative cases, in transit and at rest.\footnote{Real satellites may combine both, as relay satellites that host data-center nodes already do.} In both, a non-volatile mass memory, which keeps its content without power, holds the stored information, including archives and AI models, and its read and write rate is shared by everything that uses it. A volatile working memory, in contrast, holds the information in use, such as the model loaded for inference and the items being processed. In the \emph{in-transit} node, ingress queues receive data from the instruments and from incoming links, and egress queues, one per link, are emptied during contacts. In the \emph{at rest} node, the mass memory holds archives and models whose value depends on how often they are queried rather than on their age, and the processor reads them to answer queries, so that only small answers leave the satellite. The protocol stack also adds buffers at every layer, from the physical to the transport layer, but they hold information for milliseconds to seconds, whereas the mass memory holds it for minutes to days, the time scale of the decisions discussed in this paper. Finally, storage, computing and communication draw on one battery, charged in sunlight and drained in eclipse, so that the cost of the same operation varies with the orbital position.

Non-volatile solid-state mass memories in modern spacecraft often use NAND flash technology. Sentinel-2 adopted it to save approximately half the mass, power and volume of an implementation based on synchronous dynamic RAM (SDRAM)~\cite{mandorlo2012s2mmfu}. Over successive generations of flash memories, the power consumption per terabit has decreased from hundreds of watts to approximately ten, and the mass from tens of kilograms to around one or two kilograms per terabit~\cite{airbus2022mm}. Current units provide aggregate input and output data rates of up to $60$~Gbit/s~\cite{airbus2022mm}, shared by recording, playback for the downlink and the processor, and every read and write costs energy. 
In the optimization, this rate is shared by all flows inside the node, and it can bind before the size of the memory does.

Radiation causes bit flips and functional interrupts in flash memory, which are handled with error correction and periodic scrubbing, at a cost in energy and bandwidth. Flash cells also tolerate a limited number of write and erase cycles, and bad blocks accumulate. The capacity of Sentinel-2's memory is therefore specified at the beginning of life~\cite{mandorlo2012s2mmfu}. In the optimization, every write has a cost in lifetime, which favors cutting off or transforming information before it is written, and the usable capacity is a function of time, so a memory that looks generous at launch can be tight at the end of the mission. Mass memories have traditionally been organized into packet stores, one per data source, and are moving to file systems downlinked with the Consultative Committee for Space Data Systems (CCSDS) File Delivery Protocol~\cite{mandorlo2012s2mmfu}. 

In summary, while capacity has become cheap, keeping partitions powered and moving information in and out has not. Unlike the instruments and the radio, which are duty-cycled, the memory stays powered, so its share of the energy budget grows in eclipse and idle periods. In the optimization, this is a static energy term that depends on how many partitions are powered and on whether the battery is charging. The main price of storage, however, is time, as information will typically lose value while it waits.

\subsection{Wait, transform, cut off or move}

Each satellite stores a set of \emph{items}, which are units of information characterized by their size, age and form (e.g., raw, compressed or an inference result). The \emph{value} is what the application gains from the information it receives, e.g., the accuracy of an inference task, the timeliness of an alert or the revenue of an observation. In general, value is a function of the entire set of delivered items, together with their ages and forms, and is not additive across items. For example, a second image of the same area adds little, and a model is worthless without the data it processes. Over time, value can be constant for bulk data, a step function for a deadline, decaying for real-time observations, or growing with popularity for content at rest. Age of information is the special case of a value that only decreases with age, and the value that a transformation keeps is what semantic and task-oriented communication measures. When items are independent each item has its own value, and the value of a set is simply the sum of the values of its items. 

For each item in transit, a satellite has four options. It can \emph{wait} for a better opportunity, such as a contact, sunlight or a free processor. It can \emph{transform} the item into a smaller one that keeps part of its value, as with compression or onboard inference, or fuse it with related items, at a cost in computing and energy. It can \emph{cut} it \emph{off} when it is no longer worth keeping, because it is too old or redundant with what is already stored or delivered, freeing memory. Or it can \emph{move} it to another node, over an inter-satellite link or to the ground, where it occupies storage again. For information at rest, the same four actions take a different meaning: waiting becomes keeping an item while it is used; transforming produces smaller versions, answers or updated versions that keep most of its value; cutting off removes items whose use no longer justifies their memory; and moving replicates or migrates items towards where they are used. For instance, an AI model loses accuracy as the scenes it was trained on change. It is kept while it is accurate enough, fine-tuned on board with recent observations, replaced by a new version, and cut off once replaced, while both versions and the training data share the same memory. At any time, the best action depends on how fast the item loses value, on when the next opportunity arrives and on the price of energy, all of which change along the orbit.

\section{A Motivating Example}

\begin{figure}[t]
\centering
\includegraphics[width=\columnwidth]{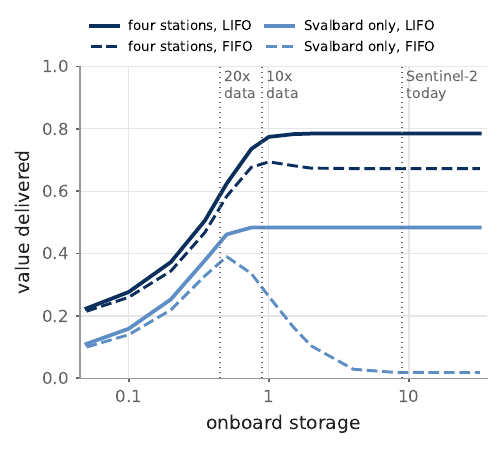}
\caption{A Sentinel-2-like mission. Value delivered versus onboard memory, in orbits of data, with the four Copernicus core stations and with Svalbard only, for the LIFO and FIFO policies. Each bit is worth $e^{-a/T}$ when downlinked at age $a$, with $T=3$~h, and $0$ if cut off. The value delivered is the sum of the worth of all downlinked bits divided by the number of bits generated, i.e., the fraction of the generated value that reaches the ground, so that $1$ means that every bit is downlinked as soon as it is generated.
Dotted lines mark the memory of Sentinel-2 with today's data volume and with $10$ and $20$ times more data.}
\label{fig:s2}
\end{figure}

We next illustrate the limits of storage in a delay-sensitive Earth-observation scenario, such as fire or flood monitoring, built on the public parameters of Sentinel-2. For this, we replay a Sentinel-2-like satellite with its orbit, its $560$-Mbit/s X-band downlink, the four Copernicus core ground stations, and about $1.2$~TB of data per day, i.e., $84$~GB per orbit. Images are treated as independent and lose value as they wait, with an exponential decay time of $3$~hours, a time scale relevant for emergency response. We compare a first-in first-out (FIFO) memory, which sends the oldest data first and cuts off new data when it is full, with the last-in first-out (LIFO) policy, which sends the newest data first and cuts off the oldest. Fig.~\ref{fig:s2} shows the value delivered, i.e., the fraction of the generated value that reaches the ground, versus the size of the onboard memory, in orbits of data.
Two observations follow:
\begin{enumerate}
\item \emph{Growing data volumes will make storage a bottleneck.} With the freshest data first, the value saturates when the memory holds about one orbit of data. Beyond that, more memory only keeps data that will be stale by the next contact. Today, the $6$-Tbit mass memory of Sentinel-2~\cite{mandorlo2012s2mmfu} holds about nine orbits, so the ground contacts, not the memory, are the bottleneck. However, higher-resolution and hyperspectral instruments will soon multiply the data volume, and near-real-time services will make data lose value faster. With $20$ times more data and the same memory, the satellite holds less than half an orbit and loses about a quarter of the value for lack of storage (dotted vertical lines in Fig.~\ref{fig:s2}). The margin shrinks further if part of the memory is reserved for information at rest, such as caches or AI models.

\item \emph{More storage can deliver less value.} When the oldest data are sent first, the value peaks at about half an orbit of memory and then falls. A larger memory accumulates a backlog of stale data that occupies every contact while fresh data wait. With Svalbard only and the memory of Sentinel-2, sending the oldest data first delivers $2\%$ of the value, against $48\%$ with the freshest first, while both send the same number of bits. With four stations, the contacts drain the backlog, but losing one of them is enough to degrade the performance severely. Operators are beginning to act on this, and Sentinel-3 now sends its most recent data first when in view of a station, which roughly halves the delivery time~\cite{esa_s3_fires}.
\end{enumerate}

Storage should therefore be designed and operated together with a policy that knows what the stored information is worth. This raises the questions addressed next: how much storage is worth having, what it can be traded for, and how to measure it.

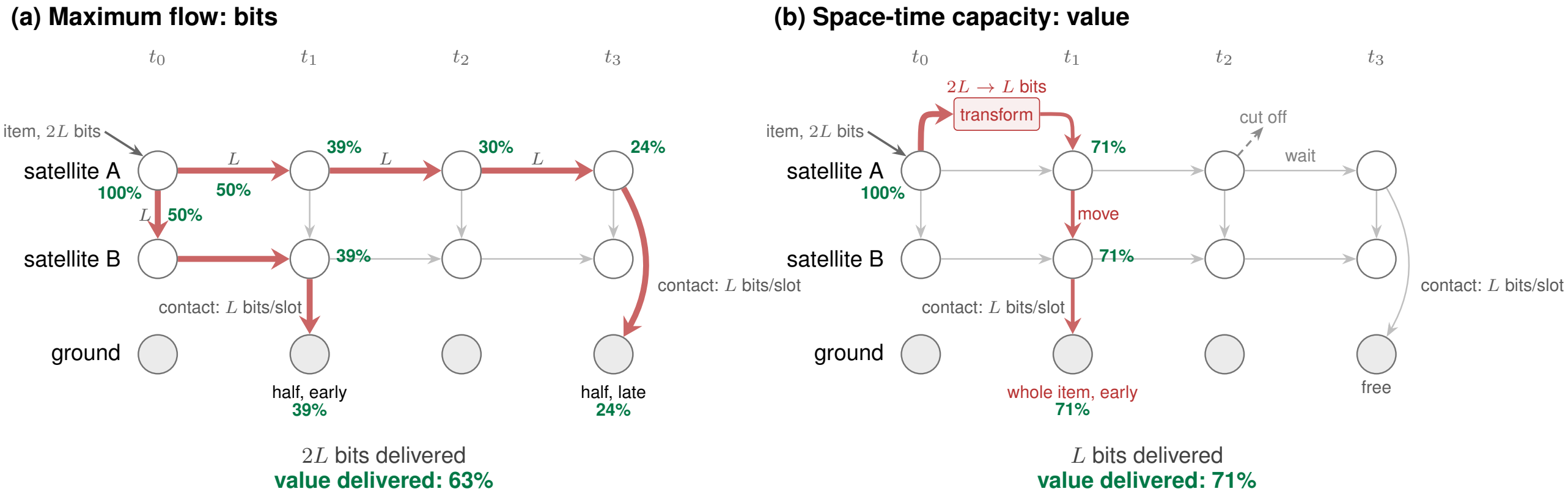
\begin{figure*}[t]
\centering
\definecolor{urg}{RGB}{184,50,50}
\definecolor{val}{RGB}{0,120,70}
\colorlet{flow}{urg!75}   

\begin{tikzpicture}[
  font=\sffamily,
  >={Stealth[length=2mm]},
  nd/.style={circle, draw=black!55, fill=white, line width=0.6pt, minimum size=5.5mm, inner sep=0pt},
  gnd/.style={nd, fill=black!8},
  base/.style={->, line width=0.6pt, black!25},
  thick/.style={-{Stealth[length=2.6mm, width=3mm]}, line width=2.4pt},
  thin/.style={-{Stealth[length=2.3mm, width=2.4mm]}, line width=1.5pt},
  elab/.style={font=\sffamily\scriptsize, text=black!65, inner sep=1.2pt},
  ttl/.style={font=\sffamily\bfseries, anchor=west},
  msg/.style={font=\sffamily\small, text=black!75, align=center},
  vtag/.style={font=\sffamily\scriptsize\bfseries, text=val, inner sep=1pt},
  inp/.style={->, line width=0.9pt, black!60},
]
\def\dx{2.15}
\newcommand{\teg}{%
  \foreach \t in {0,...,3} {
    \node[nd]  (S\t) at (\dx*\t, 2.6) {};
    \node[nd]  (B\t) at (\dx*\t, 1.35) {};
    \node[gnd] (G\t) at (\dx*\t, 0) {};
    \node[font=\sffamily\footnotesize, text=black!60] at (\dx*\t, 4.2) {$t_\t$};
  }
  \node[anchor=east, font=\sffamily\small] at (-0.4, 2.6)  {satellite A};
  \node[anchor=east, font=\sffamily\small] at (-0.4, 1.35) {satellite B};
  \node[anchor=east, font=\sffamily\small] at (-0.4, 0)    {ground};
  \foreach \t/\u in {0/1,1/2,2/3} { \draw[base] (S\t) -- (S\u); \draw[base] (B\t) -- (B\u); }
  \foreach \t in {0,...,3} { \draw[base] (S\t) -- (B\t); }
  \draw[base] (B1) -- (G1);
  \draw[base] (S3) to[out=-60, in=60] (G3);
  \node[elab, anchor=east] at ($(B1)!0.5!(G1)+(-0.06,0)$) {contact: $L$ bits/slot};
  \node[elab, anchor=west] at ($(S3)!0.62!(G3)+(0.58,0)$) {contact: $L$ bits/slot};
  \draw[inp] ($(S0)+(-0.75,0.55)$) node[left, font=\sffamily\scriptsize, inner sep=1pt] {item, $2L$ bits} -- (S0.north west);
}

\begin{scope}
  \node[ttl] at (-2.2, 4.75) {(a) Maximum flow: bits};
  \teg
  \draw[thick, flow] (S0) -- (B0) node[midway, left, elab] {$L$};
  \draw[thick, flow] (B0) -- (B1);
  \draw[thick, flow] (B1) -- (G1);
  \draw[thick, flow] (S0) -- (S1) node[midway, above, elab] {$L$};
  \draw[thick, flow] (S1) -- (S2) node[midway, above, elab] {$L$};
  \draw[thick, flow] (S2) -- (S3) node[midway, above, elab] {$L$};
  \draw[thick, flow] (S3) to[out=-60, in=60] (G3);
  \node[vtag, anchor=north east] at ($(S0.south west)+(0.02,0.02)$) {100\%};
  \node[vtag, anchor=west] at ($(S0)!0.5!(B0)+(0.1,0)$) {50\%};
  \node[vtag, anchor=north] at ($(S0)!0.5!(S1)+(0,-0.14)$) {50\%};
  \node[vtag, anchor=west] at ($(B1.east)+(0.05,0.05)$) {39\%};
  \node[vtag, anchor=south west] at (S1.north east) {39\%};
  \node[vtag, anchor=south west] at (S2.north east) {30\%};
  \node[vtag, anchor=south west] at (S3.north east) {24\%};
  \node[font=\sffamily\scriptsize, anchor=north, align=center] at ($(G1.south)+(0,-0.03)$) {half, early\\[-1pt]{\color{val}\bfseries 39\%}};
  \node[font=\sffamily\scriptsize, anchor=north, align=center] at ($(G3.south)+(0,-0.03)$) {half, late\\[-1pt]{\color{val}\bfseries 24\%}};
  \node[msg] at (3.2, -1.6) {$2L$ bits delivered\\ {\color{val}\bfseries value delivered: 63\%}};
\end{scope}

\begin{scope}[xshift=10.8cm]
  \node[ttl] at (-2.2, 4.75) {(b) Space-time capacity: value};
  \teg
  \node[draw=urg, fill=urg!8, rounded corners=1.5pt, minimum height=4.6mm,
        inner sep=2.5pt, font=\sffamily\scriptsize, text=urg] (F) at ($(S0)!0.5!(S1)+(0,0.8)$) {transform};
  \draw[thick, flow] (S0.north) .. controls +(0,0.55) and +(-0.45,0) .. (F.west);
  \draw[thin, flow] (F.east) .. controls +(0.45,0) and +(0,0.55) .. (S1.north);
  \node[elab, text=urg, anchor=south] at ($(F.north)+(0,0.02)$) {$2L\to L$ bits};
  \draw[thin, flow] (S1) -- (B1) node[midway, right, elab, text=urg] {move};
  \draw[thin, flow] (B1) -- (G1);
  \node[vtag, anchor=north east] at ($(S0.south west)+(0.02,0.02)$) {100\%};
  \node[vtag, anchor=south west] at ($(S1.north east)+(0.02,0)$) {71\%};
  \node[vtag, anchor=west] at ($(B1.east)+(0.05,0.05)$) {71\%};
  \node[font=\sffamily\scriptsize, anchor=north, align=center, text=urg] at ($(G1.south)+(0,-0.03)$) {whole item, early\\[-1pt]{\color{val}\bfseries 71\%}};
  \node[elab, text=black!50] at ($(S2)!0.5!(S3)+(0,0.22)$) {wait};
  \coordinate (X) at ($(S2)+(0.55,0.62)$);
  \draw[->, line width=0.8pt, black!45, densely dashed] (S2) -- (X);
  \node[elab, text=black!50, anchor=south] at (X) {cut off};
  \node[elab, anchor=north, align=center] at ($(G3.south)+(0,-0.03)$) {free};
  \node[msg] at (3.2, -1.6) {$L$ bits delivered\\ {\color{val}\bfseries value delivered: 71\%}};
\end{scope}

\end{tikzpicture}
\caption{A toy example on the time-expanded graph of two satellites, A and B, and the ground over four slots. Horizontal edges are storage, which moves information in time; vertical edges between A and B are the inter-satellite link, which moves it in space; and the edges to the ground are an early contact of B, at $t_1$, and a late contact of A, at $t_3$, each with a maximum rate of $L$ bits per slot. A generates an item of $2L$ bits at $t_0$, whose value decays with a decay time of four slots. Unlike storage, links and contacts take no time, so information can be moved and downlinked in the same slot. The green numbers give the value that each flow carries, as a percentage of the value of the item. (a) The maximum flow counts bits: it delivers all $2L$, half through the early contact and half through the late one, after aging in storage for three slots. 
(b) The space-time capacity counts value: the item is transformed into $L$ bits that keep $91\%$ of its value, which takes one slot and energy, so $71\%$ is left after aging; it is then moved to B and delivered whole through the early contact. This leaves the contact of A at $t_3$ free for other information. Cutting off is also depicted in the graph, although not applied in the example.
}
\label{fig:teg}
\end{figure*}
\section{Space-time capacity}
\label{sec:stc}

Network design is traditionally based on a capacity limit over all possible operations. When storage is part of the network, as in delay-tolerant and satellite networks, capacity is computed over a time-expanded graph in which storage is an edge of limited size, but it still counts bits: time in storage is free, and information delivered late is worth as much as information delivered at once. For this, we define the \emph{space-time capacity} of a network as the largest value per unit time that it can deliver by moving information in space, over links, and in time, through storage, within its storage, link, computing and energy limits.

Fig.~\ref{fig:teg} shows the time-expanded graph of a network, in which every node is replicated at every time step. Links between nodes move information in space (vertical edges), and storage edges between consecutive copies of the same node move it in time (horizontal edges). The maximum flow over this graph is the classical capacity of networks with storage, and has been used for satellite and delay-tolerant networks~\cite{li2017stag}. It counts bits, so storage edges have a size but no price, and every path that reaches the ground is equally good. The space-time capacity uses the same graph but counts value, and it is defined as
\begin{equation}
\nu \;=\; \sup_{\pi\in\Pi}\; \lim_{\tau\to\infty} \frac{1}{\tau}\, V\big(\mathcal{D}_\pi(\tau)\big),
\label{eq:stc}
\end{equation}
where $\Pi$ is the set of policies that respect the storage, link, computing and energy limits of the graph, $\mathcal{D}_\pi(\tau)$ is the information delivered or used by time $\tau$ under policy $\pi$, each item at the age it had when delivered or used, and $V$ is its value. Every time step in storage reduces the value of what it holds, so time in storage has a price, and transformation and cutting off become edges of the graph. Information at rest is a storage edge that earns value every time it is used, so information in transit and at rest are measured in the same units and compete for the same memory. When value does not decay and operations are free, $V$ counts bits and~\eqref{eq:stc} reduces to the maximum flow, so the space-time capacity is an extension.

Fig.~\ref{fig:teg} shows the difference on a toy example. A satellite generates an item that is twice as large ($2L$ bits) as what the early contact of a neighbor can deliver, and can also wait for its own, later contact. The maximum flow delivers all its bits, half ($L$ bits) through each contact, and is indifferent to the fact that the second half ages in storage, which reduces its value. The space-time capacity, on the right, transforms the original item of $2L$ bits into a smaller one of $L$ bits, which takes time and energy and loses part of its value, then moves it to the neighbor, and finally delivers it whole through the early contact. This results in fewer bits but more value, specifically $71\%$ of the value of the item instead of $63\%$.

Besides a fundamental limit, the space-time capacity is a practical tool to guide designs and to understand how decisions should be made. The policy that achieves it cuts off each item at a certain age. This age is its \emph{value life}, i.e., the age at which its remaining value, given what else is stored or delivered, no longer covers the resources needed to keep and deliver it. For instance, a duplicate of an item already delivered has a value life of zero, and an item at rest is removed once its use no longer pays for its memory. Unlike the fixed lifetime of a bundle or a time-to-live, the value life is not a property of the item alone, but depends on when the next contact comes and on the price of energy, and it changes along the orbit. The same image may be worth keeping twice as long in sunlight as in eclipse, when storage, computing and transmission draw on a battery that is not being recharged. In the Sentinel-2 example, cutting off data older than their value life is what prevents the collapse. The capacity can also show how resources trade for one another, for example, how much storage one more ground contact or one more watt-hour of battery is worth, in the spirit of the classical rules that trade memory against disk accesses in computer systems~\cite{gray1987fiveminute}. 

\section{Designing and Operating Storage}
\label{sec:design}
The space-time capacity serves two purposes: designing storage, i.e., how much of it a network needs, and operating it, i.e., what to do with each stored item. We illustrate both in simple scenarios, in which satellites generate independent items at a constant rate, whose value decays exponentially with age, and reach the ground at evenly spaced contacts. We report the space-time capacity normalized by the value generated per unit time, i.e., as the fraction of the generated value that is delivered, so that $1$ means that every item is delivered fresh. The evaluations assume a centralized decision with full knowledge of the network, so they represent a benchmark for future distributed policies.

\subsection{Design: how much storage}
\begin{figure}[t]
\centering
\includegraphics[width=\columnwidth]{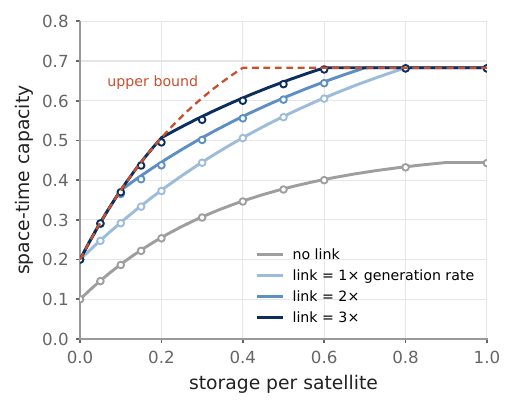}
\caption{Space-time capacity, as a fraction of the generated value, of two satellites whose contacts are half an orbit apart, connected by an inter-satellite link of $1$, $2$ or $3$ times the generation rate, versus storage per satellite, in orbits of data ($\theta=0.4$, one $10$-min contact every $100$~min per satellite). Lines: closed form; circles: numerical optimum (linear program) on the time-expanded graph. Dashed: upper bound, i.e., a single satellite with both
contacts. The upper bound is reached by links of $5$ times the generation rate or more.}
\label{fig:capacity} 
\end{figure}

Fig.~\ref{fig:capacity} shows the space-time capacity of two satellites whose contacts are half an orbit apart, connected by an inter-satellite link so that each can also use the contact of the other. Without the link, each satellite is on its own, and its space-time capacity, achieved by sending the freshest information first and cutting off the oldest, has a closed form as a fraction of the generated value,
\begin{equation}
\nu_1 = \delta + \theta_1\left(1 - e^{-m/\theta_1}\right),
\label{eq:nu1}
\end{equation}
\noindent where $\delta$ is the share of time in contact; $\theta_1=\theta(1-1/\gamma)$ is the decay ratio~$\theta$, i.e., the decay time divided by the time between contacts, corrected by the downlink rate $\gamma$ relative to the generation rate; and $m$ is the useful storage. It equals the storage $s$, in orbits of data, unless the memory is larger than what the satellite can fill between two contacts or empty during one, since that extra memory is never used. With decay, the value saturates once $s$ exceeds a few $\theta_1$, so the storage worth having is set by how fast information loses value, not by the volume of data, and beyond it only more contacts, links or transformation deliver more value. With the link, the closed form keeps the same structure,
\begin{equation}
\nu_2 = 2\delta + 2\theta_2\left(1-e^{-m_2/\theta_2}\right),
\label{eq:nu2}
\end{equation}
\noindent with $\theta_2=\theta(1-2/\gamma)$, but the useful storage $m_2$ is also limited by the link. A link of $\rho$ times the generation rate moves at most $(\rho-1)\delta$ orbits of data to the neighbor during its contact.
In Fig.~\ref{fig:capacity}, \eqref{eq:nu1} (grey) shows that without the link no amount of storage delivers more than $44\%$ of the generated value, and \eqref{eq:nu2} (blue lines) gives the capacity with links of $1$, $2$ or $3$ times the generation rate. A linear program on the time-expanded graph (circles) validates the closed form. A link of five times the generation rate reaches the ceiling of $68\%$ (dashed) with only $0.4$ orbits of storage, as if the two satellites were one with both contacts. The link thus turns the two memories into one shared memory.

Assuming that information in transit and at rest are valued in the same units and that their values add up, the closed form also sets the price of memory for information at rest. By~\eqref{eq:nu1}, one more unit of storage in transit is worth a fraction $e^{-s/\theta_1}$ of the value of fresh data, where $s$ is the storage already in use. If information at rest, such as a cache or an AI model, earns a fraction $r$ of the value of fresh data per unit of memory, it deserves the memory where it earns more than information in transit would. Information in transit should therefore keep $s = \theta_1\ln(1/r)$ orbits of memory, and the rest is worth more at rest.  With the parameters of Fig.~\ref{fig:capacity}, information at rest with $r = 10\%$ leaves about $0.9$ orbits to information in transit, and $r = 50\%$ only about $0.25$. The split is set by how fast information decays and how much its use is worth.

\subsection{Operation: which actions}
\begin{figure}[t]
\centering
\includegraphics[width=\columnwidth]{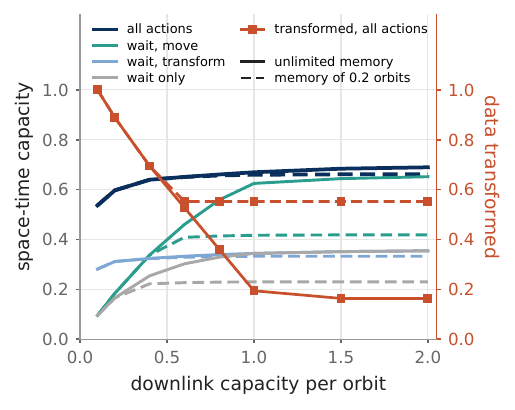}
\caption{Space-time capacity of a ring of four LEO satellites with inter-satellite links, as a fraction of the generated value (left axis), and share of the data that the optimum transforms (right axis, squares), versus
the downlink capacity per orbit, relative to the data generated per orbit, with all actions and with subsets of them. Solid: unlimited memory; dashed: memory of $0.2$ orbits of data per satellite. One $10$-min contact every $100$~min per satellite, neighbors $25$~min apart, decay time $30$~min; transforming takes $2.5$~min and produces a result with $10\%$ of the size and $85\%$ of the value; links support twice the data rate generated by each satellite.}
\label{fig:ring} 
\end{figure}

The space-time capacity also shows how storage should be used. Even for a single item, the best action depends on the rest of the network. Moving an item uses the links, the memory and the contact of a neighbor, which the neighbor also needs for its own data. In this example we consider a ring of four LEO Earth-observation satellites in the same orbital plane, connected by inter-satellite links, so that each neighbor reaches the ground station a quarter of an orbit earlier. Data leave the ring only during contacts. Each satellite can wait for a contact; transform data with onboard inference into a result that is ten times smaller and keeps $85\%$ of its value; move data, raw or transformed, to a neighbor whose contact comes sooner; or cut them off. Fig.~\ref{fig:ring} shows the space-time capacity of the ring with all four actions and with subsets of them, as the downlink capacity grows.

Moving and transforming solve different problems. While moving saves time, transforming saves bits. When the downlink is scarce, moving alone delivers no more than waiting, because the ring has the same total contact time, only shared, whereas transforming fits ten times more data through each contact.
When the downlink has spare capacity, transforming no longer helps, because a smaller item does not bring the next contact closer, and moving delivers almost all that can be delivered, as data reach the next satellite in contact while still fresh. Together, the actions are worth more than separately. With a downlink of a tenth of the data generated, the ring delivers $54\%$ of the generated value with all four actions, against $28\%$ with waiting and transforming and $10\%$ with waiting and moving: the satellites transform the data and move the small results to whichever satellite is in contact next. 
With unlimited memory, the optimum transforms all data when the downlink is scarce, but only about a fifth when the downlink can carry everything generated.
With a memory of $0.2$ orbits of data per satellite (dashed lines), more downlink stops helping once it exceeds about half of the data generated. Moving suffers most, since moved data occupy the memory of the
neighbor. For waiting and moving, the value falls from $65\%$ to $42\%$, with half of the data cut off. With all four actions, the value falls only from $69\%$ to $66\%$ and no data are cut off, i.e., transforming more than half of the data saves memory as well as downlink.

\section{Discussion and Future Work}
When information waits for minutes to days, loses value while it waits, and shares memory, processor and battery with computing and with information at rest, storage should be designed and operated for the value it preserves rather than for the bits it holds. The space-time capacity makes this value measurable, and even simple examples show that it changes the sizing, sharing and operation of storage. Our initial results open several research avenues. 

A satellite contains several memories with different costs, a processor that is itself a queue, and a shared read and write rate. Its space-time capacity can be computed on the same time-expanded graph by expanding each satellite into its internal queues, but design rules for this case are still missing, for instance on whether the read and write rate, rather than the memory size, becomes the bottleneck with onboard intelligence. Information in transit is valued once, upon delivery, whereas information at rest is valued at every use. The allocation of memory, contacts and energy between the two across a network, and the conversion of one into the other, as when observations become training data, are open problems. Satellites in different orbits, data centers in orbit and ground stations also form a storage hierarchy, which extends caching and placement to nodes whose contacts follow the orbit and whose energy follows the Sun. When value is not additive, deduplication and fusion become storage decisions that depend on the information already stored in the network or delivered. Storage can also make the network fault-tolerant: copies or coded fragments of the same information spread over several satellites add little value while all of them survive, but protect it when one fails. Space-time capacity under failure puts a cost on this redundancy.

Finally, part of the future is predictable, but weather, outages, queries and the outcome of processing are not, and each satellite observes the state of the others only with delay. Comparing the space-time capacity with and without knowledge of the future would quantify the value of forecasting. The next step is the design of distributed policies that plan on the predictable part, react to the rest, and approach the space-time capacity with local and partial knowledge.

\section*{Acknowledgment}
The author thanks Israel Leyva-Mayorga and Petar Popovski for their feedback. The author used the AI assistant Claude (Anthropic) to edit the language of the manuscript, to search and summarize related literature, and to draft the figures. All generated content was reviewed and verified by the author, who takes full responsibility for the article and its ideas.
\bibliographystyle{IEEEtran}
\bibliography{refs}
\end{document}